\documentclass[11pt,a4paper]{article}

\usepackage[margin=1in]{geometry}
\usepackage[scaled]{helvet}
\usepackage[T1]{fontenc}

\usepackage{csquotes}
\usepackage[hidelinks]{hyperref}
\usepackage{float}
\usepackage{booktabs}

\usepackage[
  backend=biber,
  style=apa,
  sorting=nyt
]{biblatex}

\usepackage{xurl}
\usepackage{graphicx}
\usepackage[table]{xcolor}
\usepackage{lineno}
\usepackage{comment}
\usepackage{titlesec}
\usepackage{indentfirst}
\usepackage{authblk}
\usepackage{tikz}
\usepackage{ragged2e}
\usepackage{fontawesome5}
\usepackage{tabularx}
\usepackage{array}
\usepackage{longtable}
\usepackage{wrapfig}
\usepackage{needspace}
\usepackage{setspace}

\usepackage[most]{tcolorbox}
\newtcolorbox{quotebox}{
    colback=gray!10,
    colframe=gray!10,
    boxrule=0pt,
    arc=2mm,
    left=4mm,
    right=4mm,
    top=3mm,
    bottom=3mm
}

\usepackage{caption}
\AtBeginDocument{\RaggedRight\setlength{\parindent}{0.5in}}

\newcommand{\rowline}{
  \arrayrulecolor{gray!30}\hline\arrayrulecolor{black}
}

\titlespacing*{\section}{0pt}{5pt}{-1pt}
\titlespacing*{\subsection}{0pt}{5pt}{-1pt}
\titlespacing*{\subsubsection}{0pt}{5pt}{-1pt}

\makeatletter
\newcommand{\addlogo}{
    \begin{tikzpicture}[remember picture,overlay]
        \node[anchor=north east, xshift=-1.75cm, yshift=-1cm]
        at (current page.north east) {
            \includegraphics[width=6cm]{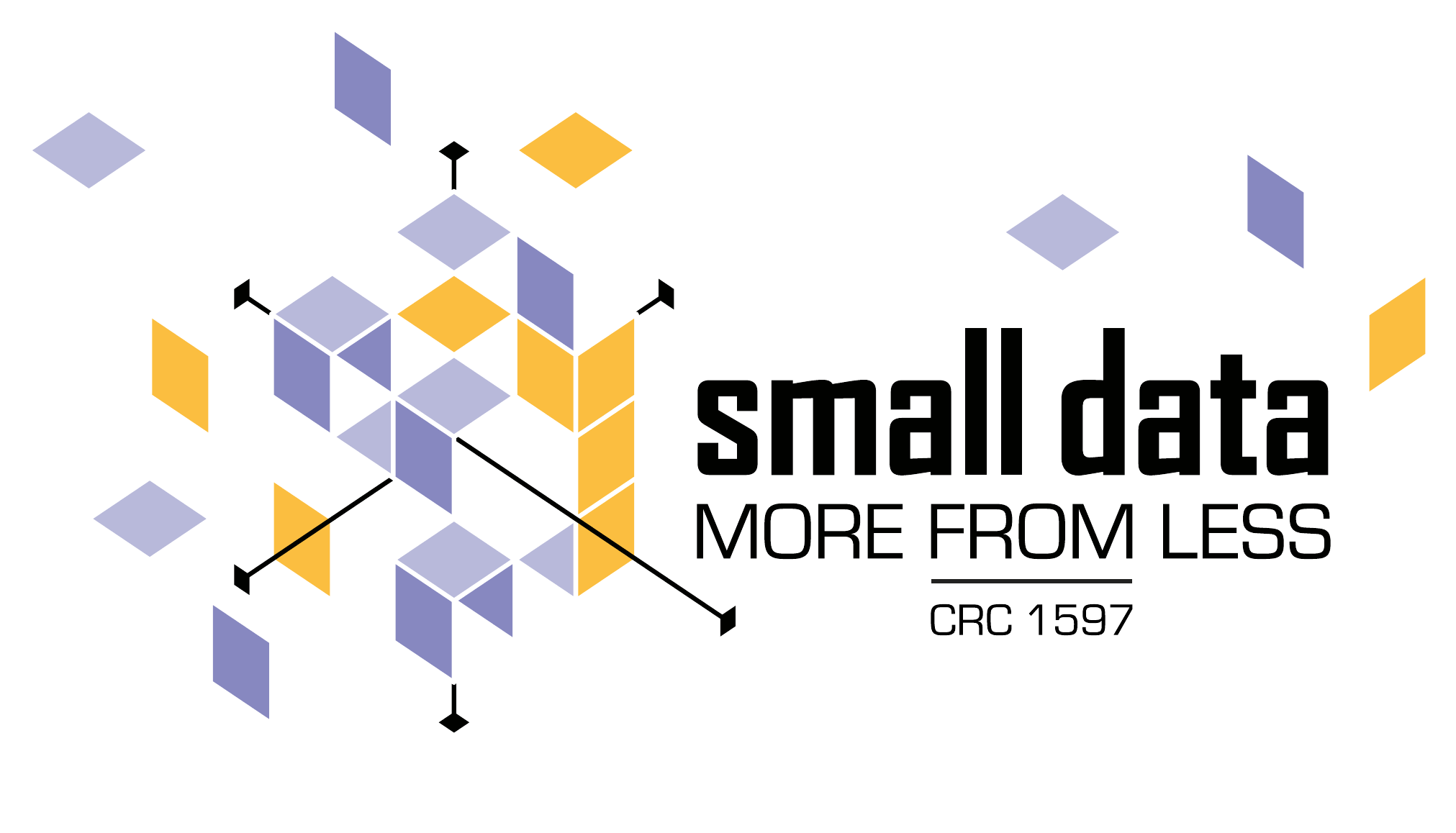}
        };
    \end{tikzpicture}
}
\makeatother

\makeatletter
\renewcommand{\maketitle}{
    \begin{center}
        \addlogo
    \end{center}
    \vspace{1cm}
    \noindent\begin{minipage}{\textwidth}
        \centering
        \hyphenpenalty=10000\exhyphenpenalty=10000
        {\fontsize{22}{24}\selectfont \bfseries \@title \par}
        \vspace{1cm}
        {\justifying \@author \par}
    \end{minipage}
}
\makeatother

\title{{Interdisciplinary Research Product Platforms for Shifting Practices in Biomedical AI -- Lessons for Research Consortia}}

\author[1]{Sophia G Connor\,\raisebox{0.1em}{\footnotesize\faEnvelope}}
\author[1]{Cristóbal Tagle Ludwig}
\author[1]{Philipp Buss}
\author[2,3]{Rolf Backofen}
\author[4]{Anna Köttgen}
\author[5]{Angelika Rohde}
\author[6,7]{Nadine Binder}
\author[1,3,6]{Harald Binder}

\affil[1]{Institute of Medical Biometry and Statistics, Faculty of Medicine and Medical Center, University of Freiburg, Freiburg, Germany}
\affil[2]{Department of Computer Science, Faculty of Engineering, University of Freiburg, Germany}
\affil[3]{Center for Integrative Biological Signalling Studies (CIBSS), University of Freiburg, Freiburg, Germany}
\affil[4]{Institute of Epidemiology and Prevention, Faculty of Medicine and Medical Center, University of Freiburg, Freiburg, Germany}
\affil[5]{Department of Mathematical Stochastics, Faculty of Mathematics and Physics, University of Freiburg, Germany}
\affil[6]{Freiburg Center for Data Analysis, Modeling and AI, University of Freiburg, Freiburg, Germany}
\affil[7]{Institute of General Practice/Family Medicine, Faculty of Medicine and Medical Center, University of Freiburg, Germany}

\date{}

\begin{document}

\maketitle

\par\vspace{0.5\baselineskip}
\small \noindent\faEnvelope~Corresponding author:
\href{mailto:sophia.nolde@uniklinik-freiburg.de}{sophia.nolde@uniklinik-freiburg.de}

\normalsize

\clearpage
\begin{abstract}
{\setlength{\leftskip}{0.5cm}
\setlength{\rightskip}{0.5cm}
Interdisciplinary biomedical AI research increasingly depends on research products beyond formal publications, including datasets, software, and contextual materials. These products often take different forms depending on the norms within the discipline and are published through discipline-specific channels. As a result, researchers outside the original field may struggle to identify relevant products which could support their research. In interdisciplinary consortia, these difficulties can hinder collaboration, creating a need for information systems that represent diverse research products and make them discoverable to a mixed scientific audience across disciplinary boundaries. This study reports a design-oriented mixed-methods case study conducted during the development of a shared research product platform within Collaborative Research Center 1597 'Small Data'. Qualitative inquiry and a consortium wide questionnaire were used to investigate existing research product practices and requirements for a shared platform, while formative prototype feedback informed its further development. The study provides recommendations for comparable interdisciplinary initiatives seeking to improve the representation and discoverability of research products and to develop platforms that support collaboration around increasingly complex AI related research.
\par}
\end{abstract}

\par
\vspace{0.5\baselineskip}

\clearpage

\section{Introduction}\label{sec:introduction}

Organizing interdisciplinary research consortia is more challenging than staying within disciplinary boundaries \parencite{Hall2018,MacLeod2018}, one factor being different cultures in communicating research outputs. For example, the type of publication and time frames for publication differ widely when bringing together researchers from mathematics, statistics, computer science, and biomedicine \parencite{Knapp2015}. This has become even more complex due to the success of artificial intelligence (AI) research approaches, which not only can change interdisciplinary research workflows \parencite{Gottweis2026}, but also what types of outputs are produced, e.g. when research software is increasingly generated by AI systems, such that the actual digital research object authored by scientists becomes the specification to the AI system \parencite{11482007,Aygun2026}. At the same time, the huge scientific gains that can materialize when bringing together scientists from AI disciplines and biomedical scientists exemplarily illustrate that it is now even more urgent to develop platforms for facilitating such interdisciplinary work.

The resulting challenge is not simply one of access, but one of representation and discoverability \parencite{wilkinson_fair_2016, wu2026bridging, kamdar2021empirical}. Different disciplines have different ways of discovering information, and report challenges in finding data given availability issues or its distribution across multiple locations, creating a human-information interaction problem \parencite{kuckertz2024datadesc, gregory2020lost}.
In biomedical AI research, this is particularly important because the methods developed in other disciplinary research may provide the basis for AI applications, but are often confined to discipline-specific workflows \parencite{postill2026integrating}. Shared information infrastructure needs to represent these heterogeneous research products in ways that make their relationships visible across disciplinary boundaries to different audiences \parencite{martin2020semantic}, as research is hindered when information remains in silos \parencite{jeffery2021not}.

The design of a shared research product platform provides a concrete context for examining this intersection of information, systems, and users. It raises questions about how distributed research products should be connected, how these connections can be implemented through metadata, navigation, and platform structures; and how different disciplinary audiences can discover new research products within existing publication and dissemination practices. Mixed-methods approaches are useful here because they can combine qualitative insight into researcher practices with broader understanding of user perceptions \parencite{wu2026bridging}. Integrating these forms of research can produce a more comprehensive foundation for infrastructure design than either approach alone \parencite{fetters2013achieving}.

This paper addresses these challenges through a design-oriented mixed-methods case study of a shared research product platform within the CRC 1597 Small Data. \textit{SmallData} is a German Collaborative Research Center (CRC) that brings together researchers from computer science, mathematics, statistics/systems modeling, and biomedicine \parencite{hackenberg_small_2025}. The consortium provides a suitable setting for this task as it brings together methodological and biomedical researchers whose work contributes to a shared biomedical AI research context, but who differ in their technical practices and publication traditions. There has already been work towards bridging disciplinary gaps within the consortium through research that specifically focuses on integrating AI tools into biomedical applications \parencite{heinzel2025advancing}. On top of this, a metadata schema tailored to small data research, designed to provide a common framework for the annotation and description of small data AI methods across consortium publications \parencite{kaier_development_2025}, has already been deployed in the research data management system, \emph{fredato} \parencite{watter2023standardized}, developed by the group of one of the principal investigators. Because fredato already supports the structured entry of consortium publications, it provides an existing foundation on which the representation of additional research product types can be developed.

The developed platform served as a design case for exploring how complex interdisciplinary research products can be organized, contextualized, and presented to different target audiences.
The findings are intended to inform comparable initiatives seeking to develop platforms that support interdisciplinary research
in the setting of increasingly complex AI-related research products.

\section{Methods}\label{sec:methods}
This study used a design-oriented, mixed-methods case study approach to examine how heterogeneous research products can be represented and made discoverable within an interdisciplinary research setting, taking into account variability across disciplinary audiences. The case was the development process for a shared research product platform within the consortium. Qualitative inquiry informed the development of a broader questionnaire, which was analyzed descriptively to characterize the consortium's research product landscape, including methodological and computational products relevant to biomedical AI work (i.e., types of products researchers produced, where and how these products were published); as well as what researchers considered useful for a shared platform. Findings from both the qualitative inquiry and questionnaire were used to examine how the platform could connect distributed products through different platform structures for disciplinary and interdisciplinary discovery. This translation was summarized in a finding-to-design mapping which linked empirical findings to design implications in the research data management (RDM) system. The resulting prototype was shared with researchers for formative feedback, which informed subsequent refinements to its design. Ethical approval for this study was sought and provided by the University of Freiburg (24-1393-S1).

In this study, we distinguished between three categories of \emph{research products}, defined as "digital objects ... resulting from a scientific process" \parencite{openaire_research_products}: \emph{New data or datasets} referred to newly generated empirical, synthetic, clinical, image, omics, text, laboratory, or other data. \emph{Research outputs} referred to computational or methodological outputs produced alongside research, including AI tools, computational models, software packages, analysis code, scripts, simulations, visualizations, and related code. \emph{Platform-related materials} referred to additional dissemination or contextual materials that could be showcased through the platform, such as slides, posters, tutorials, blog posts, videos, protocols, analysis plans, or teaching materials.

\subsection{Qualitative Inquiry}\label{sec:expertfocusinterviews}
Three expert interviews (40--60 minutes in duration) were conducted to explore researchers' production, documentation, sharing, and publication practices for research products, as well as platform-related needs. Senior researchers, such as principal investigators, were treated as experts because of their overview of project-level workflows. To complement the expert interview perspective, a single focus group interview with seven postdoctoral and doctoral researchers (60 minutes in duration) was organized. All interviews were face-to-face in English and audio-recorded. Before each interview and the focus group, participants received written study information and provided written informed consent, including consent to audio recording.

The interview protocols used for the interviews were based on a previous study conducted by the University of Freiburg  \parencite{fichtner_needs_2023}, as well as prior literature detailing research outputs and their dissemination \parencite{arguillas_10_2022, mittal_data_2023, tenopir_data_2011, klingner_overcoming_2022}. Questions were standardized and organized into four main topics: data modalities used, data sharing practices, data publication practices, and platform-related needs. The shared topic guide and its interview-specific adaptation are provided in \hyperref[supp:qualitative_protocol]{Supplementary Material~\ref*{supp:qualitative_protocol}}. The interviews were transcribed by a professional transcription service (\href{https://service.amanu.de/}{Amanu}) and pseudonymized prior to analysis. The transcriptions were analyzed using a primarily semantic thematic analysis by a study researcher in accordance with prior literature \parencite{braun_thematic_2012}. Coding combined deductive categories derived from the interview protocol with inductive codes developed from participants’ responses.

Data were analyzed to identify design relevant relationships between research products, publication locations, documentation practices, barriers, and platform-related needs. The analysis also captured participants' expectations for a shared research product platform, including features and forms of organization they considered useful. Together, these findings informed decisions about information organization and platform design. As the analysis focused on identifying explicit, concrete aspects of participants’ responses, the level of interpretive inference was relatively low. Therefore, single researcher coding was considered appropriate at this stage.

\subsection{Questionnaire Development and Implementation}\label{sec:questionnairedevel}

The questionnaire was developed from the qualitative findings and prior literature on research product publication and dissemination practices, including common publication locations \parencite{arguillas_10_2022, mittal_data_2023, tenopir_data_2011, klingner_overcoming_2022}. Categories identified in the qualitative phase were translated into closed-ended questionnaire items with predefined response options and, where appropriate, an "other" option to capture additional practices, product categories, or publication locations. In this way, the questionnaire extended the qualitative inquiry by producing a structured description of the consortium's research product landscape, such as the types of products produced and where they were published. It also captured user and platform-related needs, including desired target audiences and features. The questionnaire instrument and response options are provided in \hyperref[supp:questionnaire]{Supplementary Material~\ref*{supp:questionnaire}}. The qualitative phase showed that regular sharing beyond immediate projects was constrained by security, governance, ownership, credit, and effort-related concerns. The questionnaire therefore narrowed the focus from general sharing practices to publication practices.

Pretest interviews (n = 3) were conducted to identify whether the questionnaire items were understandable and reflected the intended meaning. The pretesting approach incorporated elements from \textcite{buschle_qualitative_2022}. Because the target population within the consortium was small, pretest participants were recruited from the Institute of Medical Biometry and Statistics, University of Freiburg. During the pretest, each participant reviewed the questionnaire with a study researcher and provided feedback on item wording, question comprehension, response options, and questionnaire structure, which was incorporated into the final questionnaire.

The questionnaire was developed in REDCap and sent to all consortium researchers as an anonymous, self-administered online survey via the consortium communication platform, Discourse. The survey remained open for 21 days, and one reminder was sent before survey close. Responses were removed if consent was not provided. Free-text responses were reviewed by two study researchers and normalized where necessary to reduce the risk of participant re-identification. Responses that could not be anonymized or normalized without altering their substantive meaning were excluded from the dataset. Questionnaire data were analyzed in R using descriptive and exploratory methods. Analyses focused on participant characteristics, frequencies and percentages of predefined response options, and review of free-text responses that clarified response categories. To protect anonymity, categories with small counts were collapsed into broader groups. For multi-response items, each selected option was counted separately; percentages may therefore sum to more than 100\%. Denominators were defined according to the relevant respondent group for each item and are reported in the corresponding tables or figure captions. Descriptive profiles by self-reported disciplinary affiliation were generated to examine heterogeneity across the consortium, however, as the subgroup sizes were small, these profiles were interpreted contextually.

\subsection{Translation into Platform Design}\label{sec:translationplatform}
Findings from the qualitative inquiry and questionnaire were reviewed together by the study team and translated into platform design decisions along three dimensions. First, they informed decisions about information representation, including which research product types needed to be distinguished and how. Second, findings informed decisions about information organization, including how researchers, publications, projects, and research products should be linked within the platform. Third, they informed decisions about human-information interaction, including navigation pathways, audience-specific entry points, and features intended to make the platform useful for researchers from different disciplinary backgrounds. For each design implication, the study team identified whether the response required changes at the RDM system level, the prototype level, or both.
The resulting decisions were discussed with the RDM system and platform development team to assess their technical feasibility and alignment with existing conventions.

\subsection{Formative Prototype Assessment}\label{sec:prototypeassessment}

A second focus group of approximately 120 minutes was conducted with researchers at different career levels and from all consortium disciplines (n = 5) to obtain feedback on the prototype. The session was designed based on prior literature emphasizing iterative evaluation of prototypes with users \parencite{sharp2019interaction, folstad2017users}. Because the aim of the focus group was to obtain feedback on the prototype's structure and function, participants were asked to complete a number of scenario-based tasks to enable task-based exploration of the platform, consistent with usability evaluation approaches \parencite{iso13407_1999}. The tasks were designed to examine how participants found the representation and discoverability of research products through publications, projects, researcher profiles, search functions, and support features. The complete task list is provided in \hyperref[supp:prototype_feedback]{Supplementary Material~\ref*{supp:prototype_feedback}}. A semi-structured focus group discussion then explored how participants interpreted the platform's organization of research product information, how they navigated its interface and support features, and how well the platform aligned with their needs. The focus group was conducted face-to-face in English,  audio-recorded, and transcribed using the same procedure described above. Informed consent, including consent to audio recording, was obtained from all participants before the session in the same manner as for the earlier interviews. Feedback was reviewed by the study team and used to identify possible refinements to the prototype.

During platform development, the study team identified agentic AI as a potentially relevant emerging audience for research product platforms. Agentic AI refers to artificial intelligence systems, typically driven by large language models (LLMs), that can execute complex chains of tasks  \parencite{acharya2025agentic}, and such systems are increasingly being incorporated into research workflows \parencite{Aygun2026, lu2026towards, bu2026empowering, qu2026crispr}. This consideration emerged after questionnaire development and was therefore not included as a predefined questionnaire category. During the prototype assessment, participants nevertheless discussed agentic AI in relation to platform navigation. The study team therefore treated agentic AI as a future-facing design consideration and consulted emerging literature on agentic AI to interpret its implications for platform design.

\section{Results}\label{sec:results}

As this is a mixed-methods study with the qualitative results influencing questionnaire development, results have been provided in an integrated manner.

\subsection{Participant Profile}

Of the 63 members within our consortium at the time of questionnaire deployment, 42 responded to the survey (66.7\%). Descriptive statistics regarding discipline, career levels, programming languages used, computational notebook use, data generation and produced research outputs can be found in Table~\ref{tab:quantitative_overview}. The majority of responders were from computer science (41\%) or statistics/systems modeling (38\%) and early career researchers (81\%).

\begin{table}[!htbp]
\centering
\begingroup
\fontsize{8.2pt}{9.7pt}\selectfont
\setlength{\tabcolsep}{3pt}
\begin{tabularx}{\linewidth}{
  >{\raggedright\arraybackslash}X
  >{\raggedleft\arraybackslash}p{0.30\linewidth}
}
\toprule
Category & Number of responders (\%) \\ 
\midrule\addlinespace[2.5pt]
{\bfseries Survey participation} & {\bfseries } \\ 
   Respondents (of all consortium members) & 42/63 (66.7\%) \\ 
{\bfseries Discipline} & {\bfseries } \\ 
   Computer Science & 17 (40.5\%) \\ 
   Statistics / Systems Modeling & 16 (38.1\%) \\ 
   Biomedicine & 12 (28.6\%) \\ 
   Mathematics & 4 (9.5\%) \\ 
{\bfseries Career level} & {\bfseries } \\ 
   Early career researcher & 34 (81.0\%) \\ 
   Group leader / PI / professor & 8 (19.0\%) \\ 
{\bfseries Codes} & {\bfseries } \\ 
   Yes & 35 (83.3\%) \\ 
{\bfseries Programming language used} & {\bfseries } \\ 
   Python & 32 (91.4\%) \\ 
   R & 16 (45.7\%) \\ 
   Other programming language(s) & 5 (14.3\%) \\ 
   C++ & 4 (11.4\%) \\ 
   MATLAB & 3 (8.6\%) \\ 
   C & 1 (2.9\%) \\ 
   Julia & 1 (2.9\%) \\ 
{\bfseries Computational notebook use} & {\bfseries } \\ 
   Yes & 21 (50.0\%) \\ 
{\bfseries Generates new data} & {\bfseries } \\ 
   Yes & 22 (52.4\%) \\ 
{\bfseries Produces research outputs} & {\bfseries } \\ 
   Yes & 37 (88.1\%) \\ 
\bottomrule
\end{tabularx}
\endgroup
\caption{Quantitative overview of survey respondents. Values are reported as n (\%). The survey participation row shows the number of respondents relative to all consortium members invited to participate. For all remaining rows, percentages are calculated using the total number of survey respondents as the denominator, except for programming languages, where percentages are based on respondents who reported coding. Early career researchers include Master's students and doctoral or postdoctoral researchers. Multi-response categories may sum to more than 100\%.}
\label{tab:quantitative_overview}
\end{table}

\subsection{Heterogeneous Research Products and Workflows}
The qualitative and quantitative findings showed that the consortium produced a heterogeneous research product landscape that extended beyond journal articles and datasets. Interviewees described computational models, scripts, software packages, analysis code, simulations, visualizations, and newly generated datasets as outputs of their research workflows. Interviewees producing new data or datasets referred to omics, clinical, image, and synthetic data. The survey confirmed this breadth, whereby 52\% of responders generated new data and 88\% produced at least one type of research output, see \autoref{tab:dissemination_gap}. Among respondents generating new data (n = 22), synthetic (46\%) and clinical data (36\%) were most common; among those producing research outputs (n = 37), computational models (70\%) and analysis code (65\%) were most common. Overall, 55\% of all respondents produced three or more distinct research output types. Descriptive profiles by self-reported disciplinary affiliation suggested overlapping but uneven product profiles within disciplines. For example, computational models were reported by most respondents affiliated with computer science and statistics/systems modeling, while biomedical respondents reported a mixed profile that included analysis code and newly generated data. Because disciplinary affiliations were not mutually exclusive and subgroup sizes were small, these profiles were treated as contextual.

Interviewees described workflows centered on Python.
The questionnaire confirmed that, from those individuals programming (83\%), most used Python (91\%) or R (46\%), see Table~\ref{tab:quantitative_overview}. Individuals who did not code either relied on software that analyzed data for them, or other individuals in their projects who performed these tasks.

\subsection{Publication and Dissemination Practices}

Publication and dissemination practices varied by product type, creating a distributed and uneven availability landscape for research products. Overall, around half (52\%) of respondents published only research outputs, 29\% published both research outputs and datasets, 2\% published datasets only. Once produced, research outputs were usually published (e.g., 96\% of those producing computational models and 88\% of those producing analysis code). Among data types generated by more than one respondent, synthetic data was published most often (70\%), followed by image and omics data (60\% each), see Table~\ref{tab:dissemination_gap}.

\begingroup
\fontsize{8.2pt}{9.7pt}\selectfont
\setlength{\tabcolsep}{3pt}
\begin{longtable}{
  >{\raggedright\arraybackslash}p{0.38\linewidth}
  >{\raggedleft\arraybackslash}p{0.25\linewidth}
  >{\raggedleft\arraybackslash}p{0.25\linewidth}
}
\toprule
Category & Produced, n~(\%) & Published, n~(\%) \\
\midrule\addlinespace[2.5pt]
\endfirsthead
\toprule
Category & Produced, n~(\%) & Published, n~(\%) \\
\midrule\addlinespace[2.5pt]
\endhead
\midrule
\multicolumn{3}{r}{\footnotesize Continued on next page} \\
\endfoot
\bottomrule
\caption{Research outputs and new data produced and published by respondents. Values are reported as n (\%). Produced in this context refers to either the production of a research output or the generation of new data. For research output rows, percentages generated are based on respondents who reported producing at least one research output. For dataset rows, percentages are based on respondents who reported generating new data. Published percentages are based on respondents who produced the corresponding product or data type. Respondents could publish some outputs of a given type and not others; Produced minus Published therefore does not equal the number of respondents who reported not publishing.}
\label{tab:dissemination_gap}
\endlastfoot
{\bfseries Research output} & {\bfseries } & {\bfseries } \\ 
   Computational models \& associated code & 26 (70.3\%) & 25 (96.2\%) \\ 
   Analysis code & 24 (64.9\%) & 21 (87.5\%) \\ 
   Visualizations \& associated code & 22 (59.5\%) & 19 (86.4\%) \\ 
   Scripts (structured, executable files) & 20 (54.1\%) & 19 (95.0\%) \\ 
   Software packages \& associated code & 16 (43.2\%) & 16 (100.0\%) \\ 
   Simulations \& associated code & 11 (29.7\%) & 10 (90.9\%) \\ 
{\bfseries New Data} & {\bfseries } & {\bfseries } \\ 
   Synthetic data & 10 (45.5\%) & 7 (70.0\%) \\ 
   Clinical data & 8 (36.4\%) & 2 (25.0\%) \\ 
   Image data (MRI, CT) & 5 (22.7\%) & 3 (60.0\%) \\ 
   Omics data & 5 (22.7\%) & 3 (60.0\%) \\ 
   Text data (survey, questionnaires) & 4 (18.2\%) & 1 (25.0\%) \\ 
   Laboratory data (tissue, blood) & 3 (13.6\%) & 1 (33.3\%) \\ 
   Any other data type & 1 (4.5\%) & 1 (100.0\%) \\ 
   Other tabular data & 1 (4.5\%) & 1 (100.0\%) \\ 
\end{longtable}
\endgroup

Research outputs were most commonly published through GitHub, which interviewees described as convenient and familiar.

\begin{quotebox}
\textit{"Because [GitHub] is industry standard."} (Focus Group Participant 3)
\end{quotebox}

\begin{figure}[H]
\centering
\includegraphics[width=0.8\textwidth]{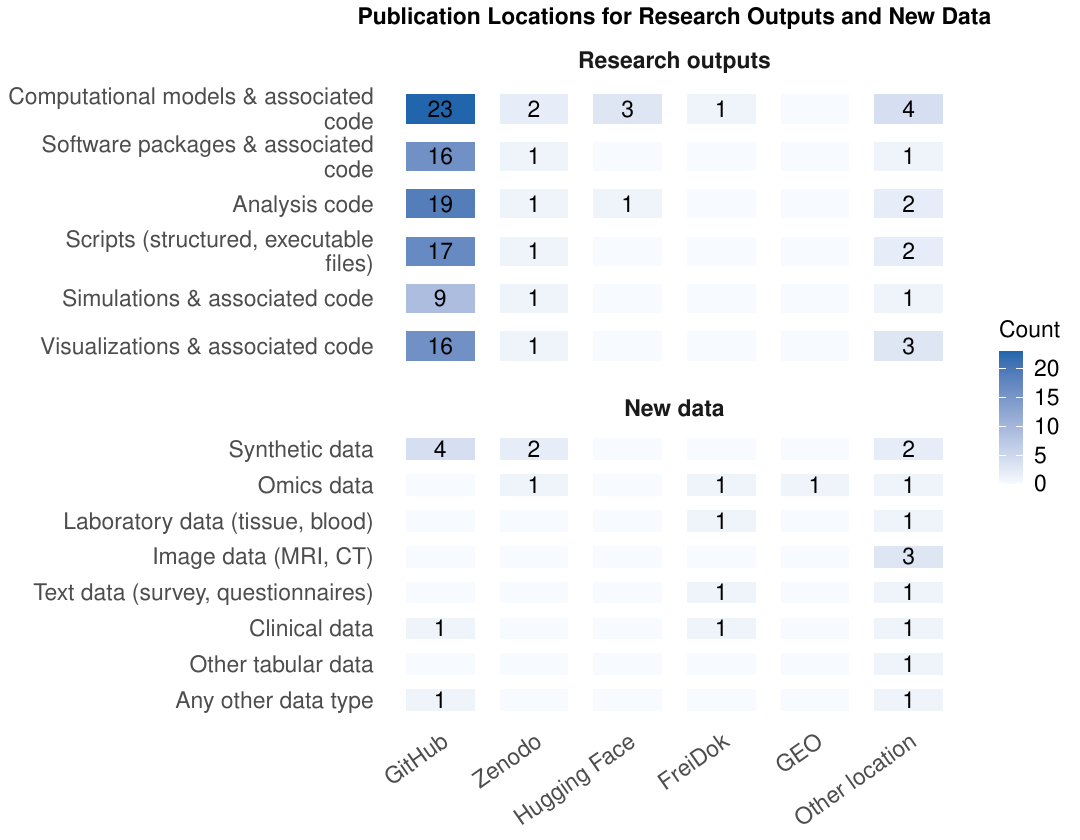}
\caption{Publication locations reported for published research outputs and new data. Counts indicate the number of participants selecting each location for each product type. Participants could select multiple locations; counts therefore do not sum to the number of participants. GEO = Gene Expression Omnibus.}
\label{fig:overview_publication_location_data_output}
\end{figure}

However, questionnaire responses showed that research output publication was not limited to one location, with respondents also reporting institutional repositories, journal supplements, discipline-specific repositories, and local or chair-level servers (reported as free-text "Other location" responses; see Figure~\ref{fig:overview_publication_location_data_output} for predefined locations). Most respondents published all research outputs in a single location (71\%), while others used two (27\%) or more (3\%) locations. Descriptive profiles by self-reported disciplinary affiliation suggested that this heterogeneity in publication location was also visible across disciplinary affiliations.

Dataset publication showed greater variation, with interviewees and questionnaire respondents reporting a mixture of institutional, general-purpose, discipline-specific, manuscript-based, laboratory, and cloud-based locations, mostly reported as free-text "Other location" responses (see Figure~\ref{fig:overview_publication_location_data_output}).

Interviewees described platform-related materials such as workshop materials, teaching resources, conference posters, and slides as outputs that required substantial work but were rarely made visible or reused beyond their immediate context.

\begin{quotebox}
\textit{"Every paper that I do, I present it also on a conference with a poster or a presentation, so this is always coming out of a project."} (Focus Group Participant 7)
\end{quotebox}

The questionnaire indicated that 76\% of researchers produced at least one platform-related material, most commonly slides (50\%) and posters (43\%). A detailed breakdown of platform-related materials is provided in \autoref{fig:platform_content_plot}.

Interviewees mentioned practical publication barriers such as ethical issues, publication delays for associated manuscripts, and the extra work involved in preparing materials for publication.

\begin{quotebox}
\textit{"Any other barriers that you have to publish your data?"} (Interviewer) \\
\textit{"Effort and ethics."} (Expert Interviewee 1)
\end{quotebox}

In the survey, 11 of the 37 respondents who produced research outputs (30\%) and 10 of the 22 who generated new data (45\%) reported at least one barrier to publication. Ethical concerns or privacy issues were among the most frequently reported barriers for both. For research outputs, they were reported as often as the effort required to prepare outputs and time constraints (5 of 11 respondents each, 45\%). For data, they were by far the most common barrier (9 of 10, 90\%), followed by ownership or copyright issues (4 of 10, 40\%). All reported barriers are summarized in \autoref{tab:barrier_comparison_table}.

\subsection{Platform Audience Needs and Use Priorities}

Participants' platform priorities showed that representation of research products alone would not be sufficient; the platform also needed to support discovery, interpretation, and use by different audiences. Interviewees highlighted the value of strong search and discovery functions to help users locate relevant research outputs, especially in the context of providing a better understanding of intra-consortium project research activities. Another participant referenced LLMs as a possible way to provide overview information about CRC research.

\begin{quotebox}
\textit{"And I think [summarizing our research] is something, if a chatbot is planned, maybe the chatbot could do"} (Focus Group Participant 3)
\end{quotebox}

\begin{figure}[H]
 \centering
 \includegraphics[width=0.74\textwidth]{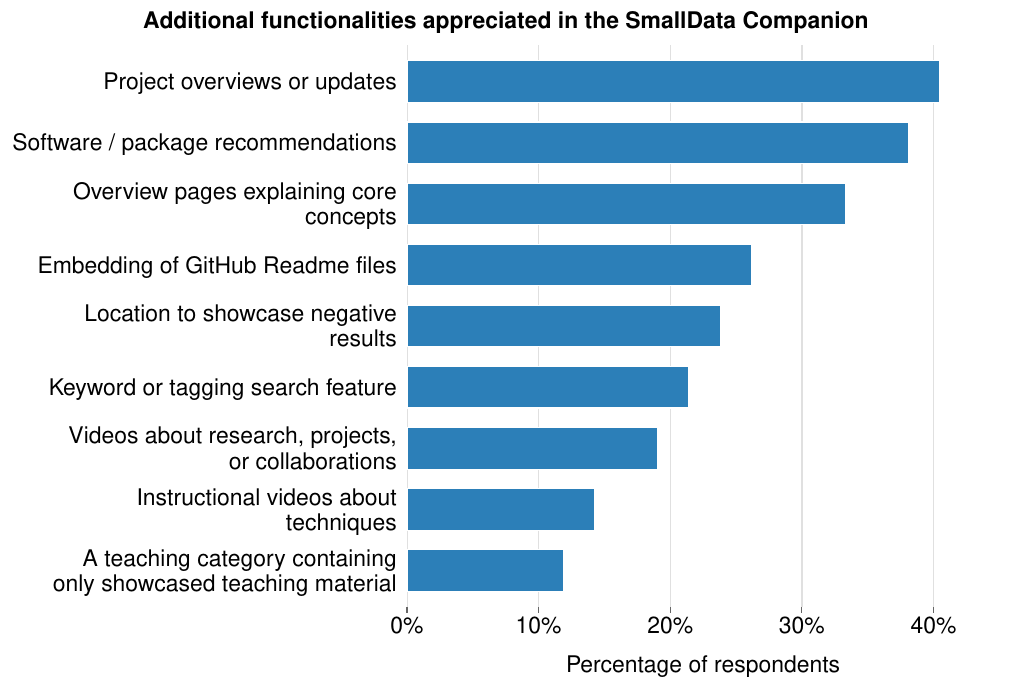}
 \caption{Additional features identified by researchers during the qualitative analysis and incorporated into the questionnaire, shown by the percentage of respondents who highlighted its importance.}
 \label{fig:feature_priorities_plot}
\end{figure}

These features were then incorporated into the questionnaire, and findings can be seen in \autoref{fig:feature_priorities_plot}.

Interviewees saw value in the platform for visibility and outreach beyond their immediate discipline context. The survey expanded this finding by identifying the audiences that researchers would like to be prioritized, particularly methods researchers, biomedical researchers, and, to a lesser extent, the general public.
While doctoral researchers (57\%) and postdoctoral researchers (48\%) were the target career levels, all other levels also received interest. Researchers were interested in reaching both other researchers outside of their community (59\%) and already identified collaborators (41\%).

\subsection{Translation of Findings into Platform Design}

Based on the mixed-methods findings, design decisions were made across the existing RDM system and new platform prototype. The resulting finding-to-design mapping is shown in \autoref{tab:finding_design_platform_mapping}.

\vspace{0.5\baselineskip}
\begingroup
\fontsize{9.0pt}{10.8pt}\selectfont

\setlength{\LTpost}{0pt}

\renewcommand{\arraystretch}{1.2}

\setlength{\aboverulesep}{0pt}
\setlength{\belowrulesep}{0pt}

\begin{longtable}{
  >{\arraybackslash}p{0.43\linewidth}
  >{\arraybackslash}p{0.24\linewidth}
  >{\arraybackslash}p{0.25\linewidth}
}

\toprule
\addlinespace[-3pt]

\textbf{Empirical Finding \& Design implication} &
\textbf{Prototype response} &
\textbf{Research data management system response} \\ 
\midrule
\endfirsthead

\toprule
\textbf{Empirical Finding \& Design implication} & \textbf{Prototype response} & \textbf{Research data management system response} \\
\midrule
\endhead

\midrule
\multicolumn{3}{r}{\textit{Continued on next page}}\\
\endfoot

\bottomrule
\caption{Finding-to-design mapping linking empirical findings to prototype and metadata responses.}
\label{tab:finding_design_platform_mapping}\\
\endlastfoot

Researchers produce a broad range of research products. The platform needs to support all types and make them distinguishable for users.
& Organize the platform so users can access and distinguish between different research products.
& Allow upload of all research types with product-specific metadata. \\ 
\rowline

Researchers already publish many research products, often on GitHub, but publication locations remain heterogeneous. The platform should improve discovery without increasing fragmentation.
& Treat the platform as a discovery layer and link to existing external repositories.
& Store location URLs in structured metadata fields, ensure common repositories such as GitHub are easily identifiable. \\
\rowline

Multiple research outputs for one publication may be stored in the same repository. 
& Allow a single repository-linked record to represent multiple related outputs.
& Use templates that allow one URL to be associated with several research output categories that are commonly published together, such as code, models, or algorithms. \\
\rowline

Datasets showed more heterogeneous publication practices than research outputs and do not require extensive metadata schema tagging. 
& Keep datasets distinguishable from research outputs.
& Use separate template fields for dataset and research outputs. \\
\rowline

Some researchers delay publication of data or outputs until the associated manuscript is available. 
& N.A.
& Include fields that support later completion of records. \\
\rowline

Platform-related materials may be valuable but are not always published. The platform needs a route for making these visible in situations where there is no appropriate external repository.
& Consider blog-style pages for suitable content.
& Provide upload options for platform-related materials. \\
\rowline

Ethical, privacy, ownership, and access restrictions may prevent open publication of research products. 
& Display contact routes and possibly a standardized request route for restricted outputs or datasets.
& Capture ownership or access conditions and contact information for restricted or unpublished products. \\
\rowline

Researchers expressed interest in instructional or project/research videos. 
& N.A.
& Add templates for video URLs and descriptions. \\
\rowline

Researchers would like project overviews, but time constraints make repeated manual updates burdensome. Project pages should reuse existing information as much as possible.
& Generate or populate project overview pages from already-entered metadata.
& Add a field linking publications or outputs to the relevant project. \\
\rowline

Linking content to researchers may increase visibility while reusing existing information.
& Generate researcher profiles from linked publications, outputs, and datasets.
& Ensure outputs and publications can be linked to researchers. \\
\rowline

Researchers expressed interest in overview pages, core concepts, software/package recommendations, and README information. The platform should combine repository-style records with extra explanatory content.
& Provide blog-style overview pages and software/package recommendation pages; README embedding deferred due to licensing constraints.
& N.A. \\
\rowline

Users need multiple routes to the same information to enable discipline-friendly navigation. 
& Enable navigation by publication, product type, location, project, person, and existing schema categories.
& Use metadata fields and schema categories to support tagging and filtering. \\
\rowline

Target audiences include biomedical researchers, methods researchers, existing / new collaborators, and non-specialist audiences. The platform should support different entry points and communication layers.
& Create audience-oriented pages, and consider explanatory support for non-specialist users. Consider a LLM which can provide explanations of CRC research to different target audiences.
& Use metadata fields and schema categories to filter publications or research products into sections appropriate for different target audiences. \\
\rowline

\end{longtable}
\endgroup

\subsubsection{Representing diverse research products}

The breadth of research products identified in the qualitative inquiry and questionnaire required representation mechanisms that could distinguish between product types, such as datasets and research outputs, without imposing a single workflow. Dataset records needed to accommodate more heterogeneous repository and storage locations, while research output records needed to represent different products such as computational models, scripts, software packages, and analysis code. The small data metadata schema was designed to capture and standardize methodological information about AI research, making it particularly relevant at the publication level and for research products such as algorithms, methods, and code \parencite{kaier_development_2025}. It was, however, less applicable to datasets and platform-related materials, for which only a subset of this information was relevant. To avoid requiring users to complete the same schema multiple times within a single publication record, the full schema was therefore applied only to products tagged as algorithms, methods, or code; while datasets required metadata describing the data itself. To support this distinction, and the heterogeneous publication locations, research product published differently or with different metadata requirements needed to be entered separately.

The RDM system was redesigned to allow entry of any number of research products within a singular publication with the requirement to specify the type of product, such as a dataset or video. Because it is often promoted to bundle algorithms, models, and code within the same repository \parencite{rosenberg2020next, porubsky2020best}, these product types could be uploaded together with a single URL to avoid duplicate data entry. For restricted research outputs and datasets, the platform needed to preserve their visibility while clearly communicating how access could be requested and under what conditions. This was supported by an option to mark research products as unpublished, with their publication status clearly indicated on the platform. Finally, the RDM system needed to support later completion when datasets or research outputs became available only after manuscript publication or additional preparation. For relevant materials that were not otherwise published online, such as presentation slides, the prototype allowed files to be uploaded and hosting directly on the platform. For content that was better suited to informal free-text communication, such as software or package recommendations, or to showcase negative results, a separate blog-style entry type was provided.

\subsubsection{Emphasizing discoverability across different users}

Because many research products were already published elsewhere, the platform was designed as a discovery layer rather than as a new hosting platform. As publications and research products arise from the same research workflow, the platform connected these to preserve the relationship and provide additional context for each output \parencite{stoudt2021principles}. Publications each had pages listing associated outputs, as well as bibliographic metadata and, where permitted, abstracts or other contextual information. Research products, by contrast, included direct links so that users could access the relevant information immediately. While researchers saw value in embedding GitHub README pages, licensing, verification, and maintenance challenges meant this was not offered.

Given the interest in project overviews and updates, publications and research products were linked to project pages that summarized the work of each project. Researchers' outputs were additionally linked to researcher profiles showing the publications and products to which each researcher had contributed. Both page types were designed to reuse existing metadata wherever possible, allowing project overviews and researcher profiles to be generated and updated automatically without requiring duplicate manual entry.

As users may approach the platform from different disciplinary backgrounds and with different search strategies, the design provided multiple access routes rather than a single navigation pathway. For example, research products could be discovered through associated publications, product type, project, researcher, or categories derived from the small data metadata schema. Additional filters, including product type, were also provided, and results could be ordered by date or publication title.

Audience differences also informed the design of entry points and explanation layers. Desired audiences included biomedical researchers, methods researchers, and non-specialist audiences, all at different career levels, which required flexible routes into the same underlying information. The platform was therefore divided into two main sections: one oriented toward publications and resources of greater relevance to biomedical audiences, and another focused on resources for methods researchers.
At this stage, researchers found it difficult to identify products specifically suited to a teaching category, and felt that the existing sections would still enable teaching-focused audiences to find relevant learning resources.

\subsection{Formative Prototype Feedback and Refinements}

Formative prototype feedback indicated that participants generally found the platform navigable, well designed and useful for gaining an overview of consortium research, but also identified refinements related to orientation, search, and research output display. Participants reported that the prototype provided too little explanatory guidance regarding its structure and function, and requested clearer introductory information.
Feedback also showed a mismatch between the initial biomedical impact vs. code separation and participants' search strategies. For example, when GitHub-hosted research outputs were placed in a biomedical/medical section because of their relevance to biomedical researchers, participants still expected to find them through a methodological or output-oriented route.

\begin{quotebox}
\textit{“I think that if I was looking for, I don't know … I want to know about a certain method, I would click on Code and if I didn't find it, I would think: Oh, it's not there.”} (Formative Prototype Focus Group Participant 3)
\end{quotebox}

Participants also requested clearer grouping of research outputs by publication. Filtering was needed not only on overview pages, but also on researcher pages where many outputs could be difficult to scroll through. The search functionality was described as insufficiently flexible, as it did not incorporate enough contextual information. Participants also raised agentic AI in relation to discovery practices, noting that such tools were increasingly becoming part of how they accessed research information. In response to this feedback, the platform was reorganized around a publication list and a consolidated research output section, with clearer indications of where associated outputs could be found. Additional refinements focused on clearer terminology, improved filtering, and more specific output displays.

\section{Discussion}\label{sec:discussion}

This study examined how interdisciplinary research initiatives, in the context of biomedical AI research, can translate disciplinary information practices and user needs into the design of a shared, standardized, research product platform.

Prior literature in the representation of research products has argued that the scholarly record extends beyond the publication itself to encompass the other resources associated with the research workflow \parencite{de2010towards}. The present case adds that, within an interdisciplinary research setting, the range of products requiring representation is extensive, and cannot necessarily be assumed in advance.
Comparable initiatives should therefore map the products generated within their particular setting before deciding what the platform should represent, so that the platform is structured to reflect the research actually undertaken. Once the representational scope has been established, a further information-organization problem is deciding to what degree different research products should be distinguished from one another, and how the representation of outputs from all disciplines should be standardized, whereby an appropriate level of specificity depends on the purpose of the system and the research practices of its context \parencite{sile2019creating}. In this setting, we found that separate categories were useful where products followed different publication pathways (i.e., publication locations) or required different metadata fields. Conversely, fine distinctions were less useful where related products were commonly bundled within the same repository (i.e., models, algorithm and code), consistent with recommendations to publish computational products together \parencite{rosenberg2020next, porubsky2020best}.

Sufficiently rich metadata and contextual documentation play a key role in effective data discovery \parencite{million2025data, wilkinson_fair_2016}, and the present case indicates a similar descriptive requirement. The consortium-specific metadata schema provided consistent, standardized terminology and could be further adapted to include information relevant to research outputs, such as publication location and research product type. Comparable initiatives need not develop a new schema; however, they should adapt an established schema to the needs of their research audience and the publications or research products at hand. As scientific artifacts can derive meaning from their relationships to other artifacts \parencite{pepe2010artifacts}, preserving these relationships helps retain the context in which a research product was originally produced and presented. In the prototype, this was implemented by representing publications through bibliographic records containing abstract text, and explicitly linking related research outputs to those records. Beyond publication-level relationships, researcher profiles provide an additional contextual pathway to information access. Research has shown that users commonly enter research information systems by searching for individual researchers and may then navigate from researcher profiles to related scholarly information \parencite{kahlon2014use}. In the present prototype, linking research products / publications to individual researchers therefore enabled the automatic generation of a researcher profile for this purpose. As project overviews and updates were the most frequently selected additional platform feature, and as this provides relevant context for our consortium, the prototype used existing links between projects and publications / research products to populate dedicated project pages. Comparable initiatives may also benefit from treating the projects as an additional organizational and navigational entry points.

Because many research products were already available online, often on GitHub or through other repositories, the platform acted as a contextual layer, retaining links to these original locations rather than requiring the products themselves to be hosted on the consortium platform. This is especially important as some research products are available as interactive online environments, such as executable notebooks or web based tools that allow users to engage directly with code or workflows. The Galaxy platform provides one example of such an environment \parencite{galaxy_community_galaxy_2026}. Preserving links to these original environments is important as embedding the products within another platform may remove or limit this interactive functionality. Overall, this design provides disciplinary researchers a shared structure for finding and accessing relevant resources beyond their own fields, including resources they might not otherwise know where to find. Contextual linking in this manner, however, has an inherent limit as it can only connect research products that already have an external digital location. In our case, researchers were producing platform-related materials that had no existing online location and therefore could not be represented through links alone. As institutional systems are important in providing visibility for outputs not suited to conventional peer-reviewed publication \parencite{lavoie2014evolving, demetres2020impact}, we created a hybrid contribution model that linked externally hosted products, but also allowed for direct hosting, presenting both resources in the same manner. Finally, representation in a research information system does not necessarily imply open access to the underlying research product. As demonstrated in this study, not all research products are published, often for a range of complex reasons. Enabling discovery of research products that are typically not open access is an important part of research discovery \parencite{contaxis2022ten}, so platforms should support controlled visibility through metadata records or contact request pathways, allowing restricted or unfinished products to be represented while keeping their access conditions explicit.

Empirical information-architecture research has shown that user groups may classify the same information differently and that these differences can affect navigation performance \parencite{bussolon2009card}. In this case, research disciplines and different desired target audiences needed to be taken into account. Unfortunately, the initial division of the platform into separate views for methodological and biomedical/medical audiences did not match participants’ expectations regarding where publications or products would be found. Therefore, disciplinary audiences should not necessarily be implemented as mutually exclusive content categories. Instead, a platform should provide multiple access routes suited to different information-seeking expectations. In the prototype, this was implemented through publication-centered grouping and metadata-based filtering, as well as separate publication and research output views, showing all available research outputs regardless of discipline.

Information science research distinguishes known-item searching, often conducted using titles or author names, from exploratory searching in which users investigate an unfamiliar information space. \parencite{schultheiss2020known, marchionini2006exploratory} The initial version of the platform primarily supported known-item retrieval search as it was limited to bibliographic data. However, feedback from the focus group indicated that limiting the search to these fields made it too restrictive. Interdisciplinary research product platforms should therefore ensure that their indexed information supports exploratory discovery as well as known-item retrieval, however, as retrieval performance was not evaluated, this remains a design consideration rather than evidence that abstract indexing improved search effectiveness.

\subsection{Limitations}
The main limitation of this study is the small sample size, which means that the platform was developed in response to the specific needs of this particular consortium and its audiences. For this reason, the platform itself should not be understood as directly transferable to other settings. Researchers may also overestimate the number of publications or research products that will be produced over the course of a project. During the design phase, this is less problematic because the aim is to map the potential range of outputs that the platform may need to accommodate. However, if the final number of outputs is substantially lower than anticipated, the resulting platform may appear sparsely populated. In such cases, an alternative structure may have been more appropriate for presenting the available research. Although the participating researchers identified a range of target audiences, platform design was only explored with individuals already involved in the consortium, and not evaluated by external representatives of those audiences. This is particularly relevant because the current platform is primarily oriented towards researchers who already have some familiarity with the type of research conducted by the consortium. We therefore recommend that future platform development include evaluation with external target users to determine whether the structure and terminology are appropriate. The potential use of LLMs was repeatedly raised as a way of making research more accessible to non-specialist audiences by providing explanations tailored to different levels of prior knowledge. However, the development and evaluation of such functionality were beyond the scope of this study.

\subsection{Future Considerations}

Some features requested during the study could not be implemented at this stage but remain relevant considerations for future development or adoption by other consortia. Due to licensing constraints, GitHub README pages were not embedded; however, if this became a priority, additional fields could be introduced to confirm repository authorship, permission to embed the content, and consent for its use on the platform. A teaching category was also identified as potentially valuable, and future development could support this by enabling researchers to provide teaching-specific materials, such as videos or tutorials, while excluding less relevant content. A simpler alternative would be to add a field identifying resources as teaching-focused, allowing such a category to be populated automatically. Where feasible, future work could also explore an LLM  to improve understanding of consortium research and potentially reduce the need for a dedicated teaching category.

Finally, research products have generally become more numerous and complex, making it increasingly difficult for humans to effectively identify all relevant products in any given search. This creates a growing need for these outputs to be machine-discoverable \parencite{wilkinson_fair_2016}; a need also reflected in the formative prototype feedback focus group, where participants noted that tools such as agentic AI already form part of their search practices. The structures applied to our prototype to support human discovery, such as descriptive metadata and consistent links between related outputs, are also relevant for agent-mediated access to research products. Additional features could be layered into the platform to further support agent-mediated access. These include an automated sitemap file that describes all relevant URLs and the dates on which they were last modified \parencite{schonfeld2009sitemaps}. Application Programming Interfaces (APIs), which provide direct access to backend metadata in JSON format, such as publication metadata, citations, and linked resources, make metadata more accessible to agents; and complete API documentation, consisting of machine- and human-readable files that explain how the APIs can be used, including the parameters they take and the outputs they are expected to return, could also support the findability of the aforementioned metadata by agents.

\section{Conclusion}\label{sec:conclusion}

This study used the development of a shared research product platform within an interdisciplinary biomedical AI consortium to identify recommendations for comparable research initiatives. The findings suggest that platform design should first clarify what needs to be represented, including distinctions between product types and availability conditions. It should then determine how these products can be organized and contextualized so that distributed research can be discovered and understood across disciplinary boundaries to different users. Although the platform was developed within a single consortium, the recommendations offer transferable considerations for initiatives seeking to improve the representation and discoverability of research across differing disciplines and target audiences.

\par\vspace{0.5\baselineskip}
\noindent\textbf{Acknowledgments}

\noindent We would like to thank all members of the CRC 1597 Small Data for participating in this study.

\par\vspace{0.5\baselineskip}
\noindent\textbf{Funding}

\noindent This work was funded by the Deutsche Forschungsgemeinschaft (DFG, German Research Foundation) -- Project-ID 499552394 -- SFB 1597.

\par\vspace{0.5\baselineskip}
\noindent\textbf{Conflict of Interest Statement}

\noindent The authors have no conflict of interests to declare.

\par\vspace{0.5\baselineskip}
\noindent\textbf{Data Availability Statement}

\noindent The data supporting the findings of this study will be made publicly available upon acceptance of the manuscript for publication.

\par\vspace{0.5\baselineskip}
\noindent\textbf{Ethics Approval and Informed Consent}

\noindent Ethical approval for this study was sought and provided by the University of Freiburg (24-1393-S1). Informed consent was taken from all participants, as detailed in the methods section.

\par\vspace{0.5\baselineskip}
\noindent\textbf{Generative AI Use Statement}

\noindent Artificial intelligence (AI) tools were used to improve text clarity and readability, identify grammatical and spelling errors, identify potentially relevant references, check reference completeness, and assist in reviewing scientific content for consistency and accuracy. All AI-assisted modifications were critically reviewed and verified by the authors, thus retaining full responsibility for the final content.

\printbibliography

@article{Hall2018,
  author    = {Hall, Kara L. and Vogel, Amanda L. and Huang, Grace C. and
               Serrano, Katrina J. and Rice, Elise L. and
               Tsakraklides, Sophia P. and Fiore, Stephen M.},
  title     = {The Science of Team Science: A Review of the Empirical Evidence and Research Gaps on Collaboration in Science},
  journal   = {American Psychologist},
  year      = {2018},
  volume    = {73},
  number    = {4},
  pages     = {532--548},
  doi       = {10.1037/amp0000319},
  issn      = {0003-066X}
}

@article{MacLeod2018,
  author    = {MacLeod, Miles},
  title     = {What Makes Interdisciplinarity Difficult? Some Consequences of Domain Specificity in Interdisciplinary Practice},
  journal   = {Synthese},
  year      = {2018},
  volume    = {195},
  number    = {2},
  pages     = {697--720},
  doi       = {10.1007/s11229-016-1236-4},
  issn      = {0039-7857}
}

@article{Knapp2015,
  author  = {Knapp, Bernhard and Bardenet, R{\'e}mi and Bernabeu, Miguel O. and
             Bordas, Rafel and Bruna, Maria and Calderhead, Ben and
             Cooper, Jonathan and Fletcher, Alexander G. and Groen, Derek and
             Kuijper, Bram and Lewis, Joanna and McInerny, Greg and
             Minssen, Timo and Osborne, James and Paulitschke, Verena and
             Pitt-Francis, Joe and Todoric, Jelena and Yates, Christian A. and
             Gavaghan, David and Deane, Charlotte M.},
  title   = {Ten Simple Rules for a Successful Cross-Disciplinary Collaboration},
  journal = {PLoS Computational Biology},
  year    = {2015},
  volume  = {11},
  number  = {4},
  pages   = {e1004214},
  doi     = {10.1371/journal.pcbi.1004214},
  issn    = {1553-7358}
}

@article{Gottweis2026,
  author    = {Gottweis, Juraj and Weng, Wei-Hung and Daryin, Alexander and
               Tu, Tao and Sirkovic, Petar and Myaskovsky, Artiom and
               Glowaty, Grzegorz and Weissenberger, Felix and
               Orlandi, Alessio and Popovici, Dan and Palepu, Anil and
               Rong, Keran and Tanno, Ryutaro and Saab, Khaled and
               Zhang, Fan and Blum, Jacob and Carroll, Andrew and
               Kulkarni, Kavita and Toma\v{s}ev, Nenad and Zverinski, Dina and
               Rendulic, Ivor and Vedadi, Elahe and Hasler, Florian and
               Rimanic, Luka and Boia, Marina and Budiselic, Ivan and
               Feinstein, Ben and Bellaiche, Mathias and Sheffer, Tom and
               Freyberg, Jan and Ratcliff, Jeremy and Bertolli, Ottavia and
               Chou, Katherine and Hassidim, Avinatan and Gokturk, Burak and
               Vahdat, Amin and Guan, Yuan and Dhillon, Vikram and
               Vaishnav, Eeshit Dhaval and Lee, Byron and Costa, Tiago R. D. and
               Penad\'es, Jos\'e R. and Peltz, Gary and Matias, Yossi and
               Manyika, James and Hassabis, Demis and Xu, Yunhan and
               Kohli, Pushmeet and Pawlosky, Annalisa and
               Karthikesalingam, Alan and Natarajan, Vivek},
  title     = {Accelerating Scientific Discovery with {Co-Scientist}},
  journal   = {Nature},
  year      = {2026},
  volume    = {655},
  number    = {8122},
  pages     = {487--496},
  doi       = {10.1038/s41586-026-10644-y},
  issn      = {1476-4687}
}

@article{Aygun2026,
  author  = {Ayg{\"u}n, Eser and Belyaeva, Anastasiya and Comanici, Gheorghe and
             Coram, Marc and Cui, Hao and Garrison, Jake and Johnston, Renee and
             Kast, Anton and McLean, Cory Y. and Norgaard, Peter and
             Shamsi, Zahra and Smalling, David and Thompson, James and
             Venugopalan, Subhashini and Williams, Brian P. and
             He, Chujun and Martinson, Sarah and Plomecka, Martyna and
             Wei, Lai and Zhou, Yuchen and Zhu, Qian-Ze and
             Abraham, Matthew and Brand, Erica and Bulanova, Anna and
             Cardille, Jeffrey A. and Co, Chris and Ellsworth, Scott and
             Joseph, Grace and Kane, Malcolm and Krueger, Ryan and
             Kartiwa, Johan and Liebling, Dan and Lueckmann, Jan-Matthis and
             Raccuglia, Paul and Wang, Xuefei Julie and Chou, Katherine and
             Manyika, James and Matias, Yossi and Platt, John C. and
             Dorfman, Lizzie and Mourad, Shibl and Brenner, Michael P.},
  title   = {An {AI} System to Help Scientists Write Expert-Level Empirical Software},
  journal = {Nature},
  year    = {2026},
  volume  = {654},
  pages   = {909--916},
  doi     = {10.1038/s41586-026-10658-6},
  issn    = {1476-4687}
}

@article{11482007,
  author  = {O'Brien, Gabrielle and Eisty, Nasir U.},
  title   = {Scientific Software in the Age of Vibe Coding},
  journal = {Computing in Science \& Engineering},
  year    = {2026},
  volume  = {28},
  number  = {1},
  pages   = {112--116},
  doi     = {10.1109/MCSE.2026.3661610}
}

@misc{openaire_research_products,
  author  = {{OpenAIRE}},
  title   = {Research Products},
  subtitle = {{OpenAIRE} Graph Documentation, Version 11.0.0},
  url     = {https://graph.openaire.eu/docs/data-model/entities/research-product/},
  urldate = {2026-04-29}
}

@article{fetters2013achieving,
  title={Achieving integration in mixed methods designs—principles and practices},
  author={Fetters, Michael D and Curry, Leslie A and Creswell, John W},
  journal={Health Services Research},
  volume={48},
  number={6, Pt 2},
  pages={2134--2156},
  year={2013},
  doi={10.1111/1475-6773.12117}
}

@online{kaier_development_2025,
  author       = {Kaier, Klaus and Benadi, Gita and Nolde, Sophia and
                  Tagle Ludwig, Cristobal and Giuliani, Claudia and
                  Engel, Felix and Watter, Manuel and Binder, Harald},
  title        = {Development and Automated Deployment of a Specialised Machine Learning Schema within a Collaborative Research Centre: An Explorative Approach Using Large Language Models},
  organization = {medRxiv},
  date         = {2025-10-06},
  doi          = {10.1101/2025.10.06.25337418},
  url          = {https://www.medrxiv.org/content/10.1101/2025.10.06.25337418v1}
}

@article{tenopir_data_2011,
	title = {Data Sharing by Scientists: Practices and Perceptions},
	volume = {6},
	issn = {1932-6203},
	shorttitle = {Data {Sharing} by {Scientists}},
	url = {https://journals.plos.org/plosone/article?id=10.1371/journal.pone.0021101},
	doi = {10.1371/journal.pone.0021101},
	language = {en},
	number = {6},
	urldate = {2025-09-24},
	journal = {PLOS ONE},
	author = {Tenopir, Carol and Allard, Suzie and Douglass, Kimberly and Aydinoglu, Arsev Umur and Wu, Lei and Read, Eleanor and Manoff, Maribeth and Frame, Mike},
	month = jun,
	year = {2011},
	pages = {e21101},
}

@article{mittal_data_2023,
	title = {Data management strategy for a collaborative research center},
	volume = {12},
	issn = {2047-217X},
	url = {https://doi.org/10.1093/gigascience/giad049},
	doi = {10.1093/gigascience/giad049},
	urldate = {2025-09-24},
	journal = {GigaScience},
	author = {Mittal, Deepti and Mease, Rebecca and Kuner, Thomas and Flor, Herta and Kuner, Rohini and Andoh, Jamila},
	month = jan,
	year = {2023},
	pages = {giad049},
}

@report{arguillas_10_2022,
  author      = {Arguillas, Florio and Christian, Thu-Mai and Gooch, Mandy and
                 Honeyman, Tom and Peer, Limor},
  title       = {10 Things for Curating Reproducible and {FAIR} Research},
  type        = {Recommendation},
  institution = {Research Data Alliance},
  year        = {2022},
  version     = {1.1},
  doi         = {10.15497/RDA00074},
  url         = {https://zenodo.org/records/6797657}
}

@online{hackenberg_small_2025,
  author = {Hackenberg, Maren and Connor, Sophia G. and Kabus, Fabian and
            Brawner, June and Markham, Ella and Hardalupas, Mahi and
            Chowdhury, Areeq and Backofen, Rolf and Köttgen, Anna and
            Rohde, Angelika and Binder, Nadine and Binder, Harald and
            {{the Collaborative Research Center 1597 Small Data}}},
  title = {{Small Data Explainer}---The Impact of Small Data Methods in Everyday Life},
  year = {2025},
  eprint = {2507.11773},
  eprinttype = {arxiv},
  doi = {10.48550/arXiv.2507.11773},
  url = {https://arxiv.org/abs/2507.11773}
}

@article{wilkinson_fair_2016,
	title = {The {FAIR} {Guiding} {Principles} for scientific data management and stewardship},
	volume = {3},
	issn = {2052-4463},
	url = {https://www.nature.com/articles/sdata201618},
	doi = {10.1038/sdata.2016.18},
	number = {1},
	journal = {Scientific Data},
	author = {Wilkinson, Mark D. and Dumontier, Michel and Aalbersberg, IJsbrand Jan and Appleton, Gabrielle and Axton, Myles and Baak, Arie and Blomberg, Niklas and Boiten, Jan-Willem and da Silva Santos, Luiz Bonino and Bourne, Philip E. and Bouwman, Jildau and Brookes, Anthony J. and Clark, Tim and Crosas, Mercè and Dillo, Ingrid and Dumon, Olivier and Edmunds, Scott and Evelo, Chris T. and Finkers, Richard and Gonzalez-Beltran, Alejandra and Gray, Alasdair J. G. and Groth, Paul and Goble, Carole and Grethe, Jeffrey S. and Heringa, Jaap and ’t Hoen, Peter A. C. and Hooft, Rob and Kuhn, Tobias and Kok, Ruben and Kok, Joost and Lusher, Scott J. and Martone, Maryann E. and Mons, Albert and Packer, Abel L. and Persson, Bengt and Rocca-Serra, Philippe and Roos, Marco and van Schaik, Rene and Sansone, Susanna-Assunta and Schultes, Erik and Sengstag, Thierry and Slater, Ted and Strawn, George and Swertz, Morris A. and Thompson, Mark and van der Lei, Johan and van Mulligen, Erik and Velterop, Jan and Waagmeester, Andra and Wittenburg, Peter and Wolstencroft, Katherine and Zhao, Jun and Mons, Barend},
	month = mar,
	year = {2016},
	pages = {160018},
}

@incollection{braun_thematic_2012,
  author    = {Braun, Virginia and Clarke, Victoria},
  title     = {Thematic Analysis},
  editor    = {Cooper, Harris and Camic, Paul M. and Long, Debra L. and
               Panter, A. T. and Rindskopf, David and Sher, Kenneth J.},
  booktitle = {{APA} Handbook of Research Methods in Psychology. Vol. 2: Research Designs: Quantitative, Qualitative, Neuropsychological, and Biological},
  pages     = {57--71},
  publisher = {American Psychological Association},
  year      = {2012},
  doi       = {10.1037/13620-004}
}

@online{klingner_overcoming_2022,
  author = {Klingner, Carsten and Denker, Michael and Grün, Sonja and
            Hanke, Michael and Oeltze-Jafra, Steffen and Ohl, Frank and
            Radny, Janina and Rotter, Stefan and Scherberger, Hans and
            Stein, Alexandra and Wachtler, Thomas and Witte, Otto and
            Ritter, Petra},
  title = {Overcoming the Reproducibility Crisis: Results of the First Community Survey of the German National Research Data Infrastructure for Neuroscience},
  organization = {bioRxiv},
  date = {2022-04-08},
  doi = {10.1101/2022.04.07.487439},
  url = {https://www.biorxiv.org/content/10.1101/2022.04.07.487439v1}
}

@article{fichtner_needs_2023,
	title = {Needs assessment towards research data management at the {Medical} {Faculty} of the {University} of {Freiburg} – {Data} of the {BE}-{KONFORM} study},
	volume = {48},
	issn = {2352-3409},
	url = {https://www.sciencedirect.com/science/article/pii/S2352340923002020},
	doi = {10.1016/j.dib.2023.109084},
	journal = {Data in Brief},
	author = {Fichtner, Urs A. and Horstmeier, Lukas M. and Brühmann, Boris A. and Binder, Harald and Knaus, Jochen},
	month = jun,
	year = {2023},
	pages = {109084},
}

@article{buschle_qualitative_2022,
	title = {The qualitative pretest interview for questionnaire development: outline of programme and practice},
	volume = {56},
	shorttitle = {The qualitative pretest interview for questionnaire development},
	doi = {10.1007/s11135-021-01156-0},
	journal = {Quality \& Quantity},
	author = {Buschle, Christina and Reiter, Herwig and Bethmann, Arne},
	month = apr,
	year = {2022},
	number = {2},
	pages = {823--842},
}

@book{sharp2019interaction,
  title     = {Interaction Design: Beyond Human-Computer Interaction},
  author    = {Sharp, Helen and Preece, Jennifer and Rogers, Yvonne},
  edition   = {5},
  year      = {2019},
  publisher = {John Wiley \& Sons},
  address   = {Indianapolis, IN},
  isbn      = {9781119547259}
}

@manual{iso13407_1999,
  author = {{International Organization for Standardization}},
  title  = {Human-Centred Design Processes for Interactive Systems},
  type   = {{ISO} Standard No. 13407:1999},
  date   = {1999-06},
  url    = {https://www.iso.org/standard/21197.html}
}

@article{folstad2017users,
  title={Users’ design feedback in usability evaluation: a literature review},
  author={F{\o}lstad, Asbj{\o}rn},
  journal={Human-centric Computing and Information Sciences},
  volume={7},
  number={1},
  pages={19},
  year={2017},
  doi={10.1186/s13673-017-0100-y}
}

@article{acharya2025agentic,
  title={Agentic {AI}: Autonomous Intelligence for Complex Goals---A Comprehensive Survey},
  author={Acharya, Deepak Bhaskar and Kuppan, Karthigeyan and Divya, B},
  journal={{IEEE} Access},
  volume={13},
  pages={18912--18936},
  year={2025},
  doi={10.1109/ACCESS.2025.3532853}
}

@article{lu2026towards,
  title={Towards End-to-End Automation of {AI} Research},
  author={Lu, Chris and Lu, Cong and Lange, Robert Tjarko and Yamada, Yutaro and Hu, Shengran and Foerster, Jakob and Ha, David and Clune, Jeff},
  journal={Nature},
  volume={651},
  number={8107},
  pages={914--919},
  year={2026},
  doi={10.1038/s41586-026-10265-5}
}

@article{bu2026empowering,
  title={Empowering {AI} Data Scientists Using a Multi-Agent {LLM} Framework with Self-Evolving Capabilities for Autonomous, Tool-Aware Biomedical Data Analyses},
  author={Bu, Dechao and Sun, Jingbo and Li, Kun and He, Zihao and Huang, Wei and
          Hu, Jinlin and Zhang, Shanshan and Lei, Shuangshuang and Huo, Peipei and
          Wang, Zhihao and Wang, Sheng and Wang, Tao and Gao, Kai and Wu, Yang and
          Zhao, Lianhe and Wang, Kai and Li, Gen and Song, Huan and Jin, Yang and
          Zhang, Kang and Chen, Runsheng and Zhao, Yi},
  journal={Nature Biomedical Engineering},
  year={2026},
  doi={10.1038/s41551-026-01634-6}
}

@article{qu2026crispr,
  title={{CRISPR-GPT} for Agentic Automation of Gene-Editing Experiments},
  author={Qu, Yuanhao and Huang, Kaixuan and Yin, Ming and Zhan, Kanghong and
          Liu, Dyllan and Yin, Di and Cousins, Henry C. and Johnson, William A. and
          Wang, Xiaotong and Shah, Mihir and Altman, Russ B. and Zhou, Denny and
          Wang, Mengdi and Cong, Le},
  journal={Nature Biomedical Engineering},
  volume={10},
  number={2},
  pages={245--258},
  year={2026},
  doi={10.1038/s41551-025-01463-z}
}

@article{kuckertz2024datadesc,
  title={{DataDesc}: A Framework for Creating and Sharing Technical Metadata for Research Software Interfaces},
  author={Kuckertz, Patrick and G{\"o}pfert, Jan and Karras, Oliver and
          Neuroth, David and Sch{\"o}nau, Julian and Pueblas, Rodrigo and
          Ferenz, Stephan and Engel, Felix and Pflugradt, Noah and
          Weinand, Jann M. and Nie{\ss}e, Astrid and Auer, S{\"o}ren and
          Stolten, Detlef},
  journal={Patterns},
  volume={5},
  number={11},
  pages={101064},
  year={2024},
  doi={10.1016/j.patter.2024.101064}
}

@article{gregory2020lost,
  title={Lost or found? Discovering data needed for research},
  author={Gregory, Kathleen and Groth, Paul and Scharnhorst, Andrea and Wyatt, Sally},
  journal={Harvard Data Science Review},
  volume={2},
  number={2},
  year={2020},
  doi={10.1162/99608f92.e38165eb}
}

@article{kamdar2021empirical,
  title={An empirical meta-analysis of the life sciences linked open data on the web},
  author={Kamdar, Maulik R and Musen, Mark A},
  journal={Scientific Data},
  volume={8},
  number={1},
  pages={24},
  year={2021},
  doi={10.1038/s41597-021-00797-y}
}

@article{jeffery2021not,
  title={Not ready for convergence in data infrastructures},
  author={Jeffery, Keith and Wittenburg, Peter and Lannom, Larry and Strawn, George and Biniossek, Claudia and Betz, Dirk and Blanchi, Christophe},
  journal={Data Intelligence},
  volume={3},
  number={1},
  pages={116--135},
  year={2021},
  doi={10.1162/dint_a_00084}
}

@incollection{martin2020semantic,
  title={Semantic linking of research infrastructure metadata},
  author={Martin, Paul and Magagna, Barbara and Liao, Xiaofeng and Zhao, Zhiming},
  booktitle={Towards Interoperable Research Infrastructures for Environmental and Earth Sciences: A Reference Model Guided Approach for Common Challenges},
  editor={Zhao, Zhiming and Hellstr{\"o}m, Margareta},
  series={Lecture Notes in Computer Science},
  volume={12003},
  pages={226--246},
  year={2020},
  publisher={Springer},
  doi={10.1007/978-3-030-52829-4_13}
}

@article{wu2026bridging,
  title={Bridging the Data Discovery Gap: User-Centric Recommendations for Research Data Repositories},
  author={Wu, Mingfang and L{\"o}ffler, Felicitas and Mathiak, Brigitte and
          Psomopoulos, Fotis and Schindler, Uwe and Aryani, Amir and
          Bodera Sempere, Jordi and Culina, Antica and Czerniak, Andreas and
          Erdmann, Chris and Gregory, Kathleen and Juty, Nick and
          Lister, Allyson and Liu, Ying-Hsang and Pearman-Kanza, Samantha},
  journal={Data Science Journal},
  volume={25},
  pages={6},
  year={2026},
  doi={10.5334/dsj-2026-006}
}

@incollection{watter2023standardized,
  title={Standardized metadata collection to reinforce collaboration in Collaborative Research Centers},
  author={Watter, Manuel and Kahle, Laura and Brunswiek, Birger and Fichtner, Urs A and Pfaffenlehner, Michelle and Werner, Frank and Gebele, Denis and Binder, Harald and Knaus, Jochen},
  booktitle={E-Science-Tage 2023: Empower Your Research--Preserve Your Data},
  editor={Heuveline, Vincent and Bisheh, Nina and Kling, Philipp},
  pages={282--288},
  year={2023},
  publisher={heiBOOKS},
  doi={10.11588/heibooks.1288.c18089}
}

@article{stoudt2021principles,
  title={Principles for data analysis workflows},
  author={Stoudt, Sara and V{\'a}squez, V{\'a}leri N and Martinez, Ciera C},
  journal={PLOS Computational Biology},
  volume={17},
  number={3},
  pages={e1008770},
  year={2021},
  doi={10.1371/journal.pcbi.1008770}
}

@article{rosenberg2020next,
  title={The next frontier: Making research more reproducible},
  author={Rosenberg, David E and Filion, Yves and Teasley, Rebecca and Sandoval-Solis, Samuel and Hecht, Jory S and Van Zyl, Jakobus E and McMahon, George F and Horsburgh, Jeffery S and Kasprzyk, Joseph R and Tarboton, David G},
  journal={Journal of Water Resources Planning and Management},
  volume={146},
  number={6},
  pages={01820002},
  year={2020},
  doi={10.1061/(ASCE)WR.1943-5452.0001215}
}

@article{porubsky2020best,
  title={Best practices for making reproducible biochemical models},
  author={Porubsky, Veronica L and Goldberg, Arthur P and Rampadarath, Anand K and Nickerson, David P and Karr, Jonathan R and Sauro, Herbert M},
  journal={Cell Systems},
  volume={11},
  number={2},
  pages={109--120},
  year={2020},
  doi={10.1016/j.cels.2020.06.012}
}

@article{postill2026integrating,
  title={Integrating artificial intelligence tools in health research},
  author={Postill, Gemma and Sedlakova, Jana and Tancredi, Stefano and Smit, Frerik and Ekongefeyin, Sintieh and Baumer, Andreas M and Chiolero, Arnaud and Bernard, J{\"u}rgen and Rosella, Laura C and von Wyl, Viktor},
  journal={npj Digital Medicine},
  volume={9},
  number={1},
  pages={598},
  year={2026},
  doi={10.1038/s41746-026-02739-7}
}

@article{heinzel2025advancing,
  title={Advancing biogeographical ancestry predictions through machine learning},
  author={Heinzel, Carola Sophia and Purucker, Lennart and Hutter, Frank and Pfaffelhuber, Peter},
  journal={Forensic Science International: Genetics},
  volume={79},
  pages={103290},
  year={2025},
  doi={10.1016/j.fsigen.2025.103290}
}

@inproceedings{schonfeld2009sitemaps,
  title = {Sitemaps: Above and beyond the crawl of duty},
  author = {Schonfeld, Uri and Shivakumar, Narayanan},
  booktitle = {Proceedings of the 18th International Conference on World Wide Web},
  pages = {991--1000},
  year = {2009},
  publisher = {ACM},
  doi = {10.1145/1526709.1526842}
}

@article{galaxy_community_galaxy_2026,
  author = {{The Galaxy Community}},
  title = {Galaxy for accessible, reproducible, and collaborative data analyses: 2026 update},
  journal = {Nucleic Acids Research},
  year = {2026},
  volume = {54},
  number = {W1},
  pages = {W105--W116},
  doi = {10.1093/nar/gkag469},
  url = {https://doi.org/10.1093/nar/gkag469}
}

@article{million2025data,
  title={Data, not documents: Moving beyond theories of information-seeking behavior to advance data discovery},
  author={Million, Anthony J and York, Jeremy and Lafia, Sara and Hemphill, Libby},
  journal={Journal of the Association for Information Science and Technology},
  volume={76},
  number={4},
  pages={649--664},
  year={2025},
  publisher={Wiley Online Library}
}

@article{pepe2010artifacts,
  title={From artifacts to aggregations: Modeling scientific life cycles on the semantic web},
  author={Pepe, Alberto and Mayernik, Matthew and Borgman, Christine L and Van de Sompel, Herbert},
  journal={Journal of the American Society for Information Science and Technology},
  volume={61},
  number={3},
  pages={567--582},
  year={2010},
  publisher={Wiley Online Library}
}

@article{de2010towards,
  title={Towards open science: the myExperiment approach},
  author={De Roure, David and Goble, Carole and Aleksejevs, Sergejs and Bechhofer, Sean and Bhagat, Jiten and Cruickshank, Don and Fisher, Paul and Hull, Duncan and Michaelides, Danius and Newman, David and others},
  journal={Concurrency and computation: Practice and experience},
  volume={22},
  number={17},
  pages={2335--2353},
  year={2010},
  publisher={Wiley Online Library}
}

@article{sile2019creating,
  title={Creating and maintaining a national bibliographic database for research output: Manual of good practices},
  author={Sile, Linda and Guns, Raf and Ivanovic, Dragan and Polonen, Janne and Engels, Tim CE},
  year={2019}
}

@article{demetres2020impact,
  title={The impact of institutional repositories: a systematic review},
  author={Demetres, Michelle R and Delgado, Diana and Wright, Drew N},
  journal={Journal of the Medical Library Association: JMLA},
  volume={108},
  number={2},
  pages={177},
  year={2020}
}

@misc{contaxis2022ten,
  title={Ten simple rules for improving research data discovery},
  author={Contaxis, Nicole and Clark, Jason and Dellureficio, Anthony and Gonzales, Sara and Mannheimer, Sara and Oxley, Peter R and Ratajeski, Melissa A and Surkis, Alisa and Yarnell, Amy M and Yee, Michelle and others},
  journal={PLoS computational biology},
  volume={18},
  number={2},
  pages={e1009768},
  year={2022},
  publisher={Public Library of Science San Francisco, CA USA}
}

@book{lavoie2014evolving,
  title={The Evolving Scholarly Record.},
  author={Lavoie, Brian and Childress, Eric and Erway, Ricky and Faniel, Ixchel and Malpas, Constance and Schaffner, Jennifer and Van der Werf, Titia},
  year={2014},
  publisher={ERIC}
}

@article{bussolon2009card,
  title={Card sorting, category validity, and contextual navigation},
  author={Bussolon, Stefano},
  journal={Journal of Information Architecture},
  volume={1},
  number={2},
  year={2009}
}

@article{kahlon2014use,
  title={The use and significance of a research networking system},
  author={Kahlon, Maninder and Yuan, Leslie and Daigre, John and Meeks, Eric and Nelson, Katie and Piontkowski, Cynthia and Reuter, Katja and Sak, Rachael and Turner, Brian and Weber, Griffin M and others},
  journal={Journal of Medical Internet Research},
  volume={16},
  number={2},
  pages={e46},
  year={2014},
  publisher={JMIR Publications Inc. Toronto, Canada}
}

@article{schultheiss2020known,
  title={Known-item searches and search tactics in library search systems: results from four transaction log analysis studies},
  author={Schulthei{\ss}, Sebastian and Linhart, Alexandra and Behnert, Christiane and Rulik, Imke and Lewandowski, Dirk},
  journal={The Journal of academic librarianship},
  volume={46},
  number={5},
  pages={102202},
  year={2020},
  publisher={Elsevier}
}

@article{marchionini2006exploratory,
  title={Exploratory search: from finding to understanding},
  author={Marchionini, Gary},
  journal={Communications of the ACM},
  volume={49},
  number={4},
  pages={41--46},
  year={2006},
  publisher={ACM New York, NY, USA}
}

\clearpage
\section*{Supplementary Material}
\appendix
\setcounter{secnumdepth}{1}
\setlength{\emergencystretch}{2em}
\setcounter{figure}{0}
\renewcommand{\thefigure}{S\arabic{figure}}
\setcounter{table}{0}
\renewcommand{\thetable}{S\arabic{table}}

\section{Qualitative Inquiry Protocol}\label{supp:qualitative_protocol}

\subsection{Data Modalities}

\begin{enumerate}
    \item What sort of data modalities do you often work with?
    \begin{itemize}
        \item Observational data, clinical data, omics, imaging data, simulation data, etc.
        \item What data are you producing? For example, datasets, models, or scripts.
    \end{itemize}

    \item Can you give me an overview of how you create your data or methodology?
    \begin{itemize}
        \item What programs are often used in your projects? For example, SPSS or RStudio.
        \item What programming languages are often used? For example, R, Python, or Julia.
        \item What file formats is this data often in?
        \item How do you document your code? Do you do this as you go, or at the end?
        \item What issues do you encounter when documenting code?
    \end{itemize}

    \item What computational notebooks are currently being used in your projects?
    \begin{itemize}
        \item For example, Jupyter Notebook or R Notebook.
        \item Why are you not using computational notebooks?
    \end{itemize}
\end{enumerate}

\subsection{Data Sharing Modalities}

Participants were given the following definition: ``Data sharing involves providing access to raw data, datasets, code, methodologies, or other research materials for others to use, analyze, or verify.''

\begin{enumerate}
    \item How often do you share your data?
    \begin{itemize}
        \item What guidelines do you need to follow in order to share your data, for example ethical requirements?
        \item What motivates you to share data?
        \item What barriers prevent you from data sharing?
    \end{itemize}

    \item Who do you share your data with?
    \begin{itemize}
        \item For example, anyone, only researchers who ask, or only other researchers in your laboratory.
        \item What processes need to be followed for these individuals to gain access to your data?
    \end{itemize}
\end{enumerate}

\subsection{Data Publication Practices}

Participants were given the following definition: ``Publication refers to the formal process of disseminating research findings, including data, code, and methodologies, through repositories, articles, papers, or reports in academic journals or other media.''

\begin{enumerate}
    \item How often do you publish your data?
    \begin{itemize}
        \item What motivates you to publish data?
        \item What barriers prevent you from data publishing?
        \item When you cannot publish your data, do you publish a codebook or data dictionary?
    \end{itemize}

    \item Where are you publishing your data?
    \begin{itemize}
        \item For example, Zenodo, GitHub, or Gene Expression Omnibus.
        \item If you are publishing different types of data, where does each type get published?
        \item Why do you publish your data in these locations? For example, because this is common in the field or because of ease of use.
    \end{itemize}
\end{enumerate}

\subsection{SmallData Companion}

\begin{enumerate}
    \item This is a content workflow of different content which could be produced during your research. What content could you produce for the SmallData Companion?
    \begin{itemize}
        \item For example, computational notebook-based tutorials, commented-code tutorials, short articles on small data techniques, locations of produced or compiled datasets, or definitions of small data terms.
    \end{itemize}

    \item How else could you incorporate your research into the SmallData Companion?

    \item What features would you find beneficial in the SmallData Companion?
    \begin{itemize}
        \item For example, a source of information about other small data publications or tutorials on small data techniques from other disciplines.
    \end{itemize}

    \item As part of the SmallData Companion, we would like to offer instructional videos as part of the tutorials. What do you think of this idea?
    \begin{itemize}
        \item What are the barriers to providing such videos?
    \end{itemize}
\end{enumerate}

\section{Questionnaire Instrument}\label{supp:questionnaire}

\begingroup
\setlength{\parindent}{0pt}
\newcommand{\appquestion}[1]{\needspace{3\baselineskip}\par\textbf{#1}\par}
\newcommand{\appoptions}[1]{\textit{Response options:} #1\par}
\newcommand{\appcondition}[1]{\textit{Displayed when:} #1\par}

\subsection{Consent}

Participants were shown the following information before beginning the questionnaire:

``Thank you for your interest in the Publication and Data Sharing Practices in Small Data: the creation of the SmallData Companion (PUB-DIS) study. This study explores publishing practices amongst researchers. Our goal is to better understand the types of materials researchers produce alongside scholarly publications, such as datasets, code, or other supplementary material, and how these materials are published. Gaining this insight will help us design and develop the SmallData Companion in a way that aligns with current research practices.

The SmallData Companion is a website where we present our research outputs.

By taking part, your responses will be recorded anonymously and analyzed. Any information that could identify you will be removed, and the resulting dataset may be shared in a public repository.''

\appquestion{Do you consent to the above?}
\appoptions{Yes; No.}

\subsection{Participant Characteristics}

\appquestion{Under which discipline in SmallData does your research fall? Tick all that apply.}
\appoptions{Mathematics; Statistics / Systems Modeling; Computer Science; Biomedicine.}

\appquestion{What career level are you? Tick which applies.}
\appoptions{Master's student; Doctoral or postdoctoral researcher; Group leader, principal investigator, or professor.}

\subsection{Material on Algorithms}

\appquestion{Which research outputs do you regularly produce? Tick all that apply.}

Participants were given the following definition: ``Research output encompasses all materials generated during the course of research, beyond conventional datasets, preprints, or publications.''

\appoptions{Computational models \& associated code; Software packages \& associated code; Analysis code; Scripts (i.e., structured, executable files); Simulations \& associated code; Visualizations \& associated code (i.e., graphical representations of data, models, or processes); Other research output; I do not produce any of the above.}

\appcondition{The free-text prompt ``Please specify what you mean by other research output'' was displayed when ``Other research output'' was selected.}

Participants who selected a research output were shown the following definition: ``Data publishing is the process of making data available online so that it can be accessed by the public.''

\appquestion{Where do you publish the selected research output?}

This question was repeated using the relevant product name for computational models and associated code, software packages and associated code, analysis code, scripts, simulations and associated code, visualizations and associated code, and any other research output specified by the participant.

\appoptions{Zenodo; GitHub; Hugging Face; FreiDok; Other location; I do not publish this data.}

\appcondition{A free-text location field was displayed when ``Other location'' was selected.}

\appquestion{What prevents you from publishing the outputs you mentioned you do not publish?}
\appcondition{Displayed when ``I do not publish this data'' was selected for at least one research output.}
\appoptions{Time constraints; Effort required to prepare data for sharing online; Ethical concerns or privacy issues; Ownership or copyright issues; Concerns that scientific credit or future publication opportunities may be reduced when the output is used by others; Concerns regarding criticism of the data or code; Involvement of API keys; No incentive to publish data; Lack of knowledge on how to publish data; Other reason.}

\subsection{Datasets on Patients, Animals, Cell Lines, and Other Sources}

\appquestion{Do you generate new data?}

Participants were given the following definitions: ``Datasets are defined as collections of a specific type of data. Data generation refers to the process of producing datasets, either through the collection of raw data (e.g., clinical data or omics data) or through the creation of synthetic data.''

\appoptions{Yes; No.}

\appquestion{What type? Tick all that apply.}
\appcondition{Displayed when the participant reported generating new data.}
\appoptions{Omics data; Laboratory data (i.e., tissue or blood samples); Electrophysiological data (i.e., EEG); Image data (i.e., MRI or CT); Text data (i.e., plain text, surveys, or questionnaires); Synthetic data (i.e., artificially generated data); Clinical data (i.e., health-related or medical information on patients); Other tabular data; Any other data type.}

\appcondition{Free-text prompts were displayed when ``Other tabular data'' or ``Any other data type'' was selected.}

Participants who selected a data type were shown the following definition: ``Data publishing is the process of making data available online so that it can be accessed by the public.''

\appquestion{Where do you publish the selected data type?}

This question was repeated using the relevant data type for omics, laboratory, electrophysiological, image, text, synthetic, clinical, other tabular, and any other data reported by the participant.

\appoptions{Zenodo; GitHub; Hugging Face; FreiDok; Gene Expression Omnibus; OSF; Dryad; Figshare; Other location; I do not publish this data.}

\appcondition{A free-text location field was displayed when ``Other location'' was selected.}

\appquestion{What prevents you from publishing this data? Tick all that apply.}
\appcondition{Displayed when ``I do not publish this data'' was selected for at least one data type.}
\appoptions{Time constraints; Effort required to prepare data for sharing online; Ethical concerns or privacy issues; Ownership or copyright issues; Concerns that scientific credit or future publication opportunities may be reduced when the dataset is published; Concerns regarding criticism of the data or code; Involvement of API keys; No incentive to publish data; Lack of knowledge on how to publish data; Other reason.}

\Needspace{8\baselineskip}
\subsection{Coding and Computational Notebooks}

\appquestion{What programming languages do you use? Tick all that apply.}
\appoptions{Python; R; Julia; MATLAB; JavaScript; C; C++; Other programming language(s); I do not code.}

\appcondition{A free-text prompt was displayed when ``Other programming language(s)'' was selected.}

\appquestion{If you do not code, how do you typically conduct activities such as data analysis or modeling? Tick all that apply.}
\appcondition{Displayed when ``I do not code'' was selected.}
\appoptions{These activities are not required in my type of research; I collaborate with other researchers who conduct these tasks; I use specialized software programs (e.g., SPSS, Stata, or NVivo) to conduct these tasks; A different way to the above options.}

\appcondition{A free-text prompt was displayed when ``A different way to the above options'' was selected.}

\appquestion{Are you currently using computational notebooks?}

Participants were given the following definition: ``Computational notebooks are interactive documents combining executable code, text, and visualizations in a single environment (i.e., Jupyter Notebooks, Google Colab notebooks, or R Notebooks).''

\appoptions{Yes; No.}

\appquestion{Which computational notebooks do you use? Tick all that apply.}
\appcondition{Displayed when the participant reported using computational notebooks.}
\appoptions{R Notebook; Google Colab notebook; Jupyter Notebook; Other computational notebook.}

\appcondition{A free-text prompt was displayed when ``Other computational notebook'' was selected.}

\appquestion{Why do you not use computational notebooks? Tick all that apply.}
\appcondition{Displayed when the participant reported not using computational notebooks.}
\appoptions{Lack of modularity or scalability; No or limited version control; I am less efficient when I use notebooks; My code is too complex for notebooks; My data library is too large for notebooks; Unable to integrate notebooks into my current research workflow; Performance limitation due to use of GPUs; I have never used them and have already developed a workflow that works for me; We have a standard workflow in our department that does not include notebooks; I prefer to code in other environments; I do not know enough about them to use them; Time consuming to learn or use; Not relevant for my type of work; Other reason.}

\appcondition{A free-text prompt requested the relevant environments when ``I prefer to code in other environments'' was selected. A separate free-text prompt was displayed when ``Other reason'' was selected.}

\subsection{Content for the SmallData Companion}

Participants were asked: ``Which of the following research outputs have you created that could be shared on our website, outside of what has already been covered in this questionnaire?'' They could select multiple responses within each of the following groups.

\appquestion{Research Conceptualization}
\appoptions{Problem scoping and refining (i.e., defining the problem and developing possible research questions); Literature review (i.e., review of the current literature); Theorems; Minor proofs (preliminary sketches, counterexamples, or model constructions); Exploration of implications, corollaries, or extensions; Other aspect of the research conceptualization process.}

\appquestion{Research Study Design}
\appoptions{Data management plan; Study protocol; Feasibility or pilot studies; Experiment or training plan; Analysis plan; Architecture or system design specification; Study or trial registration in an online database; Other aspect of the research study design process.}

\appquestion{Data Collection, Analysis, or Modeling}
\appoptions{Digital notebook or field notebook (i.e., eLabFTW); Dataset codebook; Exploratory data analysis reports; CI/CD pipelines; APIs; Questionnaire or survey protocols; Other aspect of the data collection, analysis, or modeling process.}

\appquestion{Research Dissemination}
\appoptions{Tutorials (i.e., computational notebooks); Slides from presentations or talks (i.e., at conferences); Posters from presentations or talks (i.e., at conferences); Blog posts about your research; Website pages about your research; Podcasts about your research; Videos about your research; Use case scenarios; Web application (i.e., Shiny app); Other educational materials; Other aspect of the research dissemination process.}

\appcondition{Free-text prompts were displayed when an ``other'' response was selected in any of these groups.}

\subsection{SmallData Companion Target Audiences}

\appquestion{Whom would you like to reach with the SmallData Companion?}
\appoptions{Methods researchers; Researchers from biomedicine; Researchers from other domains; General public; Pupils; Other group(s).}

\appcondition{A free-text prompt requested the relevant domains when ``Researchers from other domains'' was selected. A separate free-text prompt was displayed when ``Other group(s)'' was selected.}

\appquestion{What career level of researcher are you aiming for?}
\appcondition{Displayed when a research audience was selected.}
\appoptions{Group leader or professor; Postdoctoral researcher; Doctoral researcher; Master's student.}

\appquestion{Whom do you primarily want to reach? Please select just one option.}
\appcondition{Displayed when a research audience was selected.}
\appoptions{I would like to reach researchers outside my community with whom I have not yet had contact; I would like to reach researchers I know with whom it may be good to collaborate.}

\Needspace{8\baselineskip}
\subsection{SmallData Companion Features}

\appquestion{What additional functionalities would you appreciate in the SmallData Companion? Tick all that apply.}
\appoptions{Videos about research, projects, or collaborations; Instructional videos about techniques; Overview pages explaining core concepts; A teaching category containing only showcased teaching material; Embedding of GitHub README files; Project overviews or updates; Keyword or tagging search feature; Location to showcase negative results; Software or package recommendations.}

\appquestion{Please let us know if you have any other features you would like added, or any other information which may help us build the SmallData Companion.}
\appoptions{Free-text response.}

\endgroup

\section{Formative Prototype Task List}\label{supp:prototype_feedback}

\begin{enumerate}
    \item Find a small data publication relevant to your work. Find the associated code or dataset and decide whether you would have enough information to reuse it.
    \item Imagine you want to apply a SmallData method in your own analysis. Find code or computational resources that would help you get started.
    \item Imagine you are new to a research area within SmallData and want help understanding which resources might be relevant to your problem. Use the available support features to find guidance.
    \item Imagine you want information about what project B04, and its principal investigators and doctoral researchers, are working on. Use the platform to find further details.
\end{enumerate}

\section{Additional Descriptive Results}\label{supp:descriptive_results}

\begin{figure}[H]
    \centering
    \includegraphics[width=\textwidth]{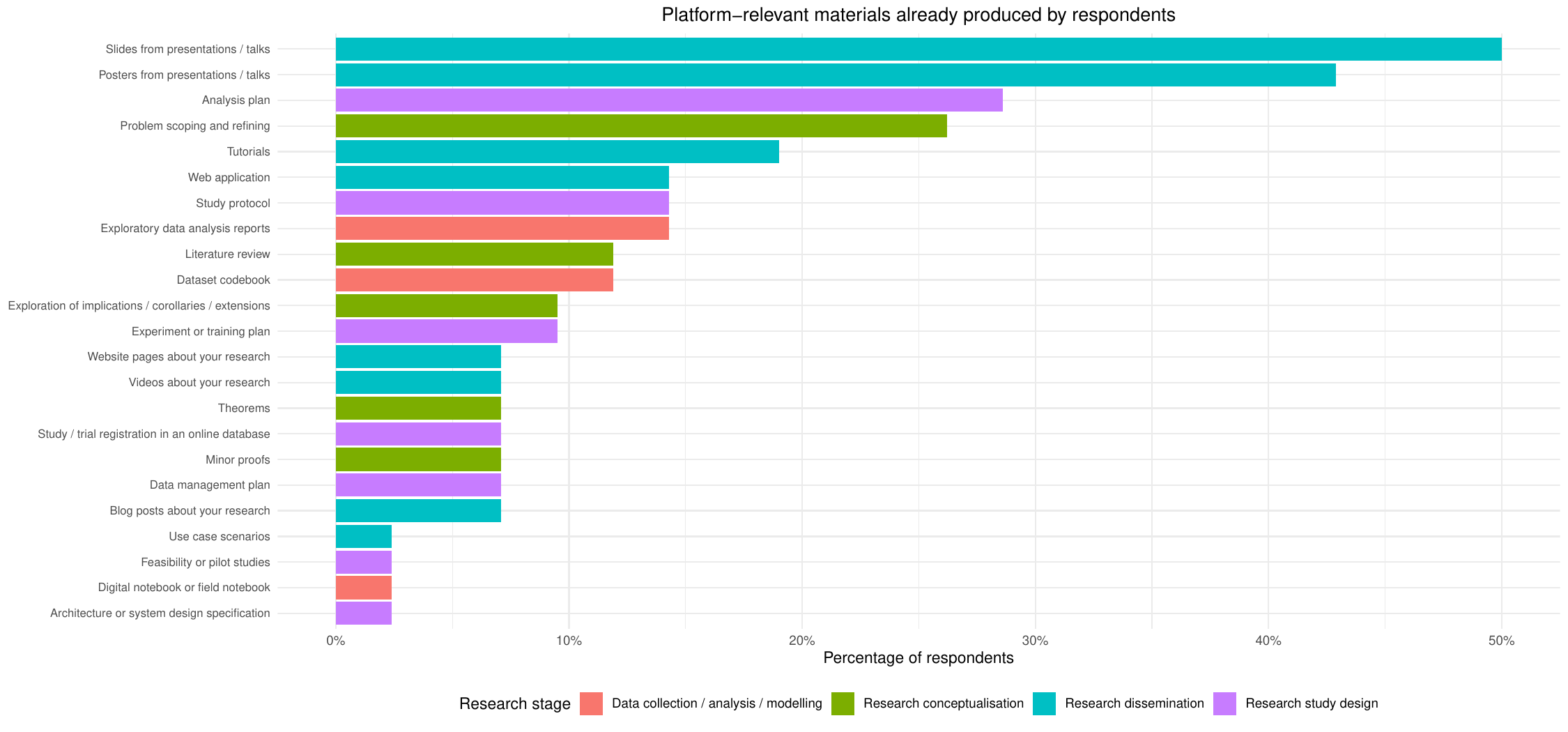}
    \caption{Platform-related materials already produced by participants.}
    \label{fig:platform_content_plot}
\end{figure}

\begin{table}[H]
\centering
\fontsize{9.0pt}{10.8pt}\selectfont
\begin{tabularx}{\linewidth}{
  >{\raggedright\arraybackslash}p{0.46\linewidth}
  >{\raggedleft\arraybackslash}p{0.20\linewidth}
  >{\raggedleft\arraybackslash}X
}
\toprule
Barrier & Research outputs, n (\%) & Datasets, n (\%) \\ 
\midrule\addlinespace[2.5pt]
Ethical concerns or privacy issues & 5 (45.5\%) & 9 (90.0\%) \\ 
Effort required to prepare data or output & 5 (45.5\%) & 2 (20.0\%) \\ 
Ownership or copyright issues & 3 (27.3\%) & 4 (40.0\%) \\ 
Time constraints & 5 (45.5\%) & 2 (20.0\%) \\ 
Other reason & 4 (36.4\%) & 1 (10.0\%) \\ 
No incentive to publish data & 3 (27.3\%) & 1 (10.0\%) \\ 
Concerns regarding criticism of the data or code & 2 (18.2\%) & 1 (10.0\%) \\ 
Concerns that scientific credit or future publication opportunities may be reduced & 2 (18.2\%) & 1 (10.0\%) \\ 
\bottomrule
\end{tabularx}
\caption{Reported barriers to publishing research outputs and datasets. Values are reported as n (\%) among respondents who reported at least one barrier for the corresponding category. Multiple barriers could be selected. Rows are ordered by the total number of mentions across both categories.}
\label{tab:barrier_comparison_table}
\end{table}

\end{document}